\documentclass[conference]{IEEEtran}

\usepackage{amsmath,amssymb}
\usepackage{cite}
\usepackage{graphicx}
\usepackage{xcolor}
\usepackage{tikz}
\usetikzlibrary{positioning,arrows.meta,fit,calc,shapes.geometric,decorations.pathreplacing,backgrounds}
\usepackage{booktabs}
\usepackage{multirow}
\usepackage{enumitem}
\PassOptionsToPackage{hyphens}{url}
\usepackage[hidelinks]{hyperref}
\usepackage[no-math]{fontspec}
\providecommand{\Description}[1]{}

\makeatletter
\def\qq@thirdlevel#1.\@nil{\subsubsection{#1}}
\renewcommand{\paragraph}[1]{\qq@thirdlevel#1\@nil}
\makeatother

\newcommand{\sys}{QuickQuery}
\newcommand{\Sref}[1]{Section~\ref{#1}}
\newcommand{\Fref}[1]{Figure~\ref{#1}}
\newcommand{\Tref}[1]{Table~\ref{#1}}

\newcommand{\SFkQqUsd}{\$3.13}
\newcommand{\SFkQqWall}{594}
\newcommand{\SFkAthUsd}{\$7.10}
\newcommand{\SFkAthWall}{2,018}
\newcommand{\SFkAthWallRunOne}{2,222}
\newcommand{\SFkCostRatio}{0.44}
\newcommand{\SFkWallRatio}{0.29}
\newcommand{\SFkCheaper}{20}
\newcommand{\SFkFaster}{12}
\newcommand{\SFkQSeventeenWall}{34}
\newcommand{\SFkQEighteenWall}{39}
\newcommand{\SFkQSevEightGap}{1,084}
\newcommand{\SFtkQqUsd}{\$42.21}
\newcommand{\SFtkAthUsd}{\$93.53}
\newcommand{\SFtkAthWall}{26,100}
\newcommand{\SFtkWallRatio}{0.13}
\newcommand{\SFtkCostRatio}{0.45}
\newcommand{\SFtkCheaper}{20}
\newcommand{\SFhAthMaxWall}{25.2}
\newcommand{\SFtkWall}{3,455}
\newcommand{\SFtkMaxWall}{389}
\newcommand{\SFtkDataTiB}{3.43}
\newcommand{\SFtkRowsBillion}{86.6}
\newcommand{\SFhQqUsd}{\$0.24}
\newcommand{\SFhQqWall}{378}
\newcommand{\SFhAthUsd}{\$0.69}
\newcommand{\SFhAthWall}{156}
\newcommand{\SFhCostRatio}{0.34}
\newcommand{\SFhWallRatio}{2.43}
\newcommand{\MemRows}{23,010}
\newcommand{\MemQueries}{187}
\newcommand{\MemScanN}{8,012}
\newcommand{\MemScanZeroPct}{73.8}
\newcommand{\MemScanNonPool}{420}
\newcommand{\MemShuffleN}{14,823}
\newcommand{\MemShuffleNonPool}{190}
\newcommand{\MemScanRssFrac}{8.1}
\newcommand{\MemShuffleRssFrac}{15.0}
\newcommand{\MemOverSeventy}{5}
\newcommand{\MemMaxRssFrac}{73.5}
\newcommand{\MemFinalN}{174}
\newcommand{\MemSpilledN}{1}
\newcommand{\NetMedian}{74}
\newcommand{\SmallCheaperX}{2.6}
\newcommand{\SFkByteRatio}{1.04}
\newcommand{\SFkByteWithin}{20}
\newcommand{\SFkByteQSeventeen}{1.56}
\newcommand{\SFkByteQEighteen}{1.37}
\newcommand{\SFkBestUsd}{\$2.84}
\newcommand{\SFkQqMinWall}{7.7}
\newcommand{\SFkShortN}{13}
\newcommand{\SFkShortQqFaster}{4}
\newcommand{\SFkLongN}{9}
\newcommand{\SFkLongQqFaster}{8}
\newcommand{\SFkShortQqWall}{272}
\newcommand{\SFkShortAthWall}{215}
\newcommand{\SFkLongQqWall}{322}
\newcommand{\SFkLongAthWall}{1,803}
\newcommand{\LambdaVcpuHour}{\$0.0829}
\newcommand{\FargateVcpuHour}{\$0.0395}
\newcommand{\SubstratePriceRatio}{2.1}

\begin{document}
\title{QuickQuery: A Distributed SQL Engine on Serverless Functions}

\author{\IEEEauthorblockN{Dmitry Kuznetsov}
\IEEEauthorblockA{Eon\\
Tel Aviv, Israel\\
dima@eon.io}
\and
\IEEEauthorblockN{Assaf Natanzon}
\IEEEauthorblockA{Eon\\
Tel Aviv, Israel\\
assaf@eon.io}}

\maketitle

\begin{abstract}
Analytical SQL over cloud object storage runs on a cluster of virtual machines,
billed even when idle, or on Amazon Athena, billed for the bytes that each query
reads. Serverless functions, such as AWS Lambda, bill only while running, but
each stops after 15 minutes and is killed when it exceeds its memory. Published
engines on functions run only some of the 22 TPC-H queries at 1\,TB and above.
We present \sys{}, a SQL engine on AWS Lambda that runs all 22 queries at
1\,TB and at 10\,TB. Among the published engines on functions that we
surveyed, it is the first to report this. A coordinator function splits
each query into tasks for worker functions. Workers exchange data through
Amazon S3, which charges per request, so each task writes its output as one
object. A task that runs out of memory fails alone and is retried on a larger
function. The coordinator records its progress in S3, so a new coordinator can
take over before the time limit. At 1\,TB, \sys{} ran all 22 queries at 44\% of
Athena's cost, in 29\% of its time. Athena was faster on most queries that
took it under 30 seconds, and \sys{} was faster on 8 of the 9 longer ones. At 10\,TB, \sys{} ran all 22
queries at 45\% of Athena's price for the same workload, in 13\% of its time.
\sys{} is deployed at Eon (eon.io), a cloud backup company, where it runs SQL
over database backups and over a managed data lake.

\end{abstract}

\begin{IEEEkeywords}
serverless computing, query processing, cloud functions, AWS Lambda, object
storage, distributed SQL
\end{IEEEkeywords}

\section{Introduction}
\label{sec:intro}

Many organizations keep their analytical data in a cloud object store such as
Amazon S3, as files in Parquet, an open columnar file
format~\cite{apache_parquet_format,zaharia2021lakehouse}. Two kinds of systems
commonly run SQL queries over this data~\cite{tan2019choosing}. The first is a
provisioned engine, such as Trino~\cite{fuller2022trino} or Spark
SQL~\cite{armbrust2015sparksql}, on a cluster of virtual machines. The cluster
is billed for every hour that it runs, including the hours in which no query
runs. The second is a query service that the cloud provider operates, such as
Amazon Athena~\cite{aws-athena-pricing}. Athena needs no cluster and charges
\$5 for each terabyte that a query reads.

Serverless functions offer a third choice. A function, such as an AWS Lambda
function, is a program that the cloud provider runs on request. The provider
bills each run by the millisecond, at a price proportional to the memory of
the function. An engine built on functions therefore costs nothing between
queries. Functions also have three limits~\cite{aws-lambda-limits}. First, a
function stops after at most 15 minutes. Second, its memory size is fixed when
it starts, and the platform kills the function if it uses more. Third, a
function cannot accept incoming network
connections~\cite{hellerstein2019serverless}. Engines on functions therefore
pass intermediate data between functions through the object store, which
charges for every read and every write. Each function also has a local disk of
up to 10\,GB, which is deleted when the function ends.

Several research engines run SQL on functions with their data in S3. Among
them are Starling~\cite{perron2020starling}, Lambada~\cite{muller2020lambada},
and Skyrise~\cite{bodner2025skyrise}. They are evaluated on
TPC-H~\cite{tpch}, a benchmark of 22 analytical queries over generated tables.
The benchmark generates its tables at a chosen scale factor, and scale factor
1,000 produces about 1\,TB of data. At this scale, Starling reports 19 of the
22 queries. Lambada reports queries 1 and 6, and Skyrise reports queries 1, 6,
and 12. The Skyrise authors chose these three queries because they exchange
little data between functions~\cite{bodner2025skyrise}. Unmodified Apache
Spark has also run on Lambda, and it completed all 22 queries at
100\,GB~\cite{wawrzoniak2024offtheshelf}. Among the published engines on
functions that we know of, none reports all 22 queries at 1\,TB or more.

Running all 22 queries requires the engine to join and aggregate large inputs.
A distributed engine runs a query in stages, and it runs each stage as
parallel tasks. Between two stages, the engine shuffles the rows. Each task of
the sending stage is called a \emph{producer}. It splits its output rows into
partitions by the value of the join or grouping key. Each task of the
receiving stage is called a \emph{consumer}, and it reads some of these
partitions. On functions, every shuffle goes through the object store, so its
cost depends on the number of requests. Each join or aggregation
also keeps a hash table in memory. The engine learns the size of this table
only when it reads the data, but it must choose the memory size of each
function before that. Finally, the program that schedules the tasks is called
the \emph{coordinator}. When it runs as a function, it also stops after 15
minutes.

This paper presents \sys{}, a distributed SQL engine on AWS Lambda. \sys{}
uses Apache DataFusion~\cite{lamb2024datafusion}, an embeddable query engine,
to plan each query and to execute each task. The coordinator is also a
function, so no machine runs between queries. It starts worker functions, and
each worker runs many tasks.
Because a worker runs many tasks, the coordinator needs a way to send new
tasks to a running worker. The coordinator and each worker first exchange
their network addresses through a shared database table. They then open a
direct connection with UDP hole punching, a technique for connecting two
machines that cannot accept incoming connections~\cite{ford2005p2p}. This
connection carries only task assignments and completion reports. All data
between tasks moves through S3, so that it remains available after the
function that wrote it has ended. \Sref{sec:architecture} describes this
architecture.

\Sref{sec:mechanisms} describes one mechanism for each of these three
problems: the requests of a shuffle, the fixed memory size, and the
coordinator's time limit. The first mechanism reduces the number of S3 requests in a shuffle.
Each producer writes all of its partitions into one S3 object, and it keeps
the rows of each partition together, even when it writes its output in many
pieces. A consumer then reads its partition from each producer as two byte
ranges, and in a rare case as three. Compared with a layout that writes the chunks in the order in
which they are produced, this layout cuts the GET requests of the
shuffle by 93.6\% and the cost of the engine by 48.6\% on TPC-H at 100\,GB.
The second mechanism handles the fixed memory size. The
coordinator estimates the memory of each task and places the task on a worker
whose memory covers the estimate. Each task runs in its own process. When a
worker runs short of memory, it stops the task whose memory is furthest
above its estimate, and the other tasks continue. The worker reports the
memory that the stopped task had reached. When this exceeds the estimate, the
coordinator uses it to place the next run of the task on a worker with more
memory. The third mechanism lets a query run longer than
the coordinator's 15-minute limit. The coordinator records the events of the
query, such as task completions, in a log in S3. Before its limit, it starts
a successor, which reads the log, connects to the running workers, and
continues the query.

\sys{} reads tables through a catalog interface, which maps each table name to
its data files and their metadata. It reads tables in Apache
Iceberg~\cite{apache_iceberg_spec}, an open table format that lists the data
files of each version of a table. \sys{} was built at Eon (eon.io), a cloud backup
company, and is deployed there. Eon's backup service uses \sys{} to restore
selected records of a backed-up database. A user writes a SQL query against
the backup, and only the result rows leave the region of the backup. The same
catalog interface reads these backups in Eon's own format and the Iceberg
tables of Eon's managed data lake (\Sref{sec:formats}).

\Sref{sec:evaluation} compares \sys{} with Athena on TPC-H at 100\,GB,
1\,TB, and 10\,TB. Athena is the baseline because it is the serverless
service that a user would run instead of \sys{}: it needs no cluster, charges
per query, and reads the same tables in place. The research engines on
functions are not such an alternative, since none of them reports the full
workload, and the only public code among them, that of Skyrise, runs
hand-written plans and accepts no SQL.

At 1\,TB, one run of the 22 queries cost \SFkQqUsd{} on \sys{} and
\SFkAthUsd{} on Athena, so \sys{} cost 44\% as much, and its total time was
29\% of Athena's. Athena's wall times fall into two groups, with 13 queries
under 30\,s and 9 queries over 33\,s. Athena was faster on 9 of the 13 short
queries, and \sys{} was faster on 8 of the 9 long ones. At 100\,GB, every
Athena query took under 30\,s. There, \sys{} cost 66\% less than Athena, but
the sum of its wall times was about 2.4 times that of Athena.

At 10\,TB, \sys{} completed all 22 queries for \SFtkQqUsd{}, and each query
took under 7 minutes. For query 18, the coordinator replaced the hash join
with a sort-merge join, because the hash table did not fit in the largest
function. Athena cost \SFtkAthUsd{} and took \SFtkAthWall{}\,s for the same
workload, so \sys{} cost 45\% of Athena's price in 13\% of its time.
No benchmark query reached 15
minutes, so we tested the coordinator handoff separately by forcing it during
query 7 at 1\,TB. The successor completed the query, and the log recorded no
task run twice.

\sys{} shows that a complete distributed SQL engine can run large analytical
workloads entirely on serverless functions, despite the three limits that have
held back earlier engines: the request cost of a shuffle through the object
store, the fixed memory of a function, and the bounded lifetime of a function.
This paper makes four contributions.
\begin{enumerate}[leftmargin=*,nosep]
\item A shuffle layout in S3 for a producer that writes its output in many
pieces. Each producer writes one object, as in
Starling~\cite{perron2020starling}. However many times the producer flushes
its output, a consumer reads each partition from this object as two byte
ranges, or as three when the producer's local disk fills, and the producer's
PUT requests are bounded by the size of its output (\Sref{sec:shuffle}).
\item Task-level containment and a retry sized from the measured peak memory.
Lambada runs its engine in a child process, so that an out-of-memory error is
reported~\cite{muller2020lambada}. \sys{} runs several tasks in one worker,
stops only the task that outgrows its memory, and runs this task again on a
larger worker (\Sref{sec:memory}).
\item A durable coordinator protocol that lets a query survive the expiry of
its coordinator without restarting the running workers. The coordinator of
Skyrise is also a function~\cite{bodner2025skyrise}. In \sys{}, a successor
replays an event log in S3 and takes over the running workers
(\Sref{sec:handoff}).
\item The first report, among the published SQL engines on functions that we
surveyed, of all 22 TPC-H queries at both 1\,TB and 10\,TB, with cost and
wall time against Athena (\Sref{sec:evaluation}).
\end{enumerate}

\section{Background}
\label{sec:background}

This section describes the prices and limits that shape an engine on
functions. It first compares how the three kinds of systems from
\Sref{sec:intro} charge for a query. It then describes the limits of AWS Lambda and
the features of Amazon S3 that \sys{} uses. We write sizes of memory and disk
in binary units, as AWS does for Lambda. For example, 1\,MB is $2^{20}$ bytes.
Network rates are decimal, so 1\,Mbit/s is $10^{6}$ bits per second.

\subsection{Three Ways to Pay for a Query}
\label{sec:bg-pricing}

A provisioned engine, such as Trino or Spark SQL, runs on a cluster of virtual
machines that the user rents. The user pays for each machine from the moment
that it starts until it stops, whether or not a query is running. When queries
arrive only a few times a day, the cluster is idle for most of the hours that
the user pays for. A cluster that is started for each query avoids these idle
hours, but every query then waits for the machines to start. Managed
warehouses automate this. A Snowflake or Databricks SQL warehouse stops when
it is idle and starts again when a query arrives, and a provisioned Amazon
Redshift cluster can be paused and resumed on a
schedule~\cite{snowflake-warehouses,databricks-sql-warehouse,aws-redshift-pause}.
These services charge for the compute capacity of the warehouse for the time
that it runs.

Athena charges \$5 for each terabyte that a query reads from S3, and it
charges for at least 10\,MB per query~\cite{aws-athena-pricing}. We count a
terabyte as $2^{40}$ bytes. The charge does not depend on how long the query runs or on
how much work it does on each byte.

Lambda bills each invocation of a function for its memory size multiplied by
its running time, which it measures in milliseconds. It also charges \$0.20 per
million invocations. For functions on ARM processors in the AWS region
us-east-1, the price is \$0.0000133334 per GB-second, that is, for one
gigabyte of memory held for one second~\cite{aws-lambda-pricing}.
Lambda gives a function CPU in proportion to its memory. A function with
1,769\,MB receives one virtual CPU, and a function with 10,240\,MB receives
six~\cite{aws-lambda-limits}. Keeping one virtual CPU busy for an hour on
Lambda therefore costs \LambdaVcpuHour{}. An engine on functions pays nothing
between queries, and each query pays only for the memory and time of the
functions that it uses.

\subsection{Limits of Functions}
\label{sec:bg-functions}

A client \emph{invokes} a function, and Lambda runs the invocation in a
\emph{sandbox}, an isolated virtual machine that Lambda may reuse for later
invocations of the same function. A query engine on functions must work
within the following limits of Lambda~\cite{aws-lambda-limits}. The first
three were introduced in \Sref{sec:intro}.
\begin{itemize}[leftmargin=*,nosep]
\item An invocation runs for at most 15 minutes.
\item The memory size of a function is fixed in its configuration, between
128 and 10,240\,MB. When the program in a sandbox uses more, Lambda ends the
sandbox.
\item A sandbox has no network address to which another program can connect.
It can open outgoing connections~\cite{hellerstein2019serverless}.
\item By default, each sandbox has a network bandwidth of 625\,Mbit/s, which is
74.5\,MB/s, at every memory size. Our deployment uses the default.
\item Each sandbox has between 512 and 10,240\,MB of local disk, which is
deleted when the sandbox ends.
\end{itemize}
The memory limit has the most severe consequence. When an operator in a
sandbox needs more memory than the sandbox has, it receives no error that it
could handle. Such an error would let the
operator \emph{spill}, that is, write part of its state to local disk and
continue. Lambda ends the whole sandbox instead. The caller learns only that
the sandbox ran out of memory, and not which part of the work caused it. A
sandbox can run several pieces of work at once, and all of them are lost.

\subsection{Amazon S3}
\label{sec:bg-s3}

A program writes an
object to Amazon S3 with a PUT request and reads it with a GET request, which
may ask for a byte range of the object. In us-east-1, S3 charges \$0.005 per 1,000 PUT or LIST requests
and \$0.0004 per 1,000 GET requests. Moving data between S3 and a function in
the same region costs nothing per byte~\cite{aws-lambda-pricing}. For the
short-lived objects that a query writes and reads, the cost therefore depends
mainly on the number of requests. A \emph{lifecycle rule} deletes the objects
under a prefix a fixed time after they were written.

The shuffle layout of \Sref{sec:shuffle} relies on the \emph{multipart
upload}. A writer uploads an object as up to 10,000 numbered \emph{chunks},
which S3 calls parts, in any order and in parallel. S3 then assembles the
chunks in ascending order of their numbers. The chunk numbers do not need to
be consecutive, and every chunk except the last must be at least
5\,MB~\cite{aws-s3-multipart}. The event log of
\Sref{sec:handoff} relies on the \emph{conditional write}. A PUT with the header
\texttt{If-None-Match:~*} succeeds only if no object with that key exists. When
several writers race for one key, exactly one of them
succeeds~\cite{aws-s3-conditional}.

\section{Architecture}
\label{sec:architecture}

This section describes the parts of \sys{} and follows one query from
submission to result. The design keeps in S3 everything that a query needs in
order to continue. A sandbox holds only the state of the tasks that it is
running. The three mechanisms of \Sref{sec:mechanisms} rely on this
property.

\begin{figure*}[t]
\centering
\includegraphics[width=0.72\textwidth]{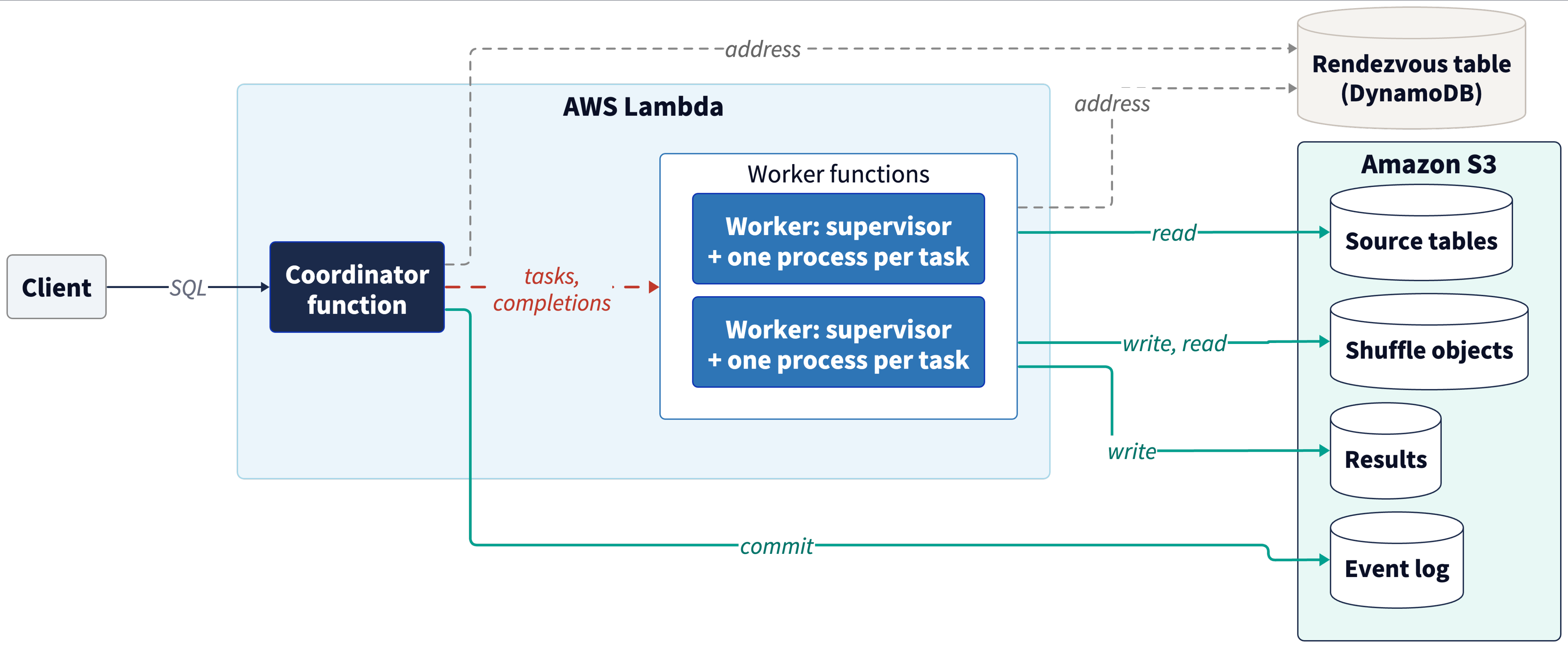}
\caption{Components of \sys{}. The coordinator and the workers are sandboxes of
two Lambda functions. Solid green arrows carry data through S3. The dashed red
arrow carries task assignments and completion reports over a direct UDP
connection, which the coordinator and each worker open after they exchange
their addresses through the rendezvous table.}
\Description{A client sends SQL to a coordinator function. The coordinator
sends tasks to worker functions over a direct connection. Workers read source
tables, write and read shuffle objects, and write results in S3. The
coordinator commits to an event log in S3. Both publish their addresses in a
DynamoDB rendezvous table.}
\label{fig:architecture}
\end{figure*}

\subsection{Components}
\label{sec:components}

\Fref{fig:architecture} shows the components. \sys{} is written in Rust. It
uses Apache DataFusion~\cite{lamb2024datafusion}, version 55.1, to parse and
plan SQL and to
execute fragments of the physical plan over Apache Arrow, a columnar format for data in
memory~\cite{apache_arrow_format}. DataFusion runs inside one process. The
parts that distribute a query belong to \sys{}: the cut of the plan into
stages, the scheduling of tasks on workers, the shuffle through S3, the
handling of memory failures, the event log, and the parallel scan of tables.
A query reads tables from \emph{catalogs}.
A catalog is a named collection of tables, and \Sref{sec:formats} describes
the catalogs that \sys{} supports.

\paragraph{Stages and tasks.} \sys{} runs a query as a set of \emph{stages}. A
stage is a piece of the physical plan that runs as parallel \emph{tasks}, and
each task handles a different part of the stage's input. The plan is cut into
stages at the points where rows must be repartitioned by a key, for example
before a hash join or a grouping. We call such a point an \emph{exchange}, and
the repartitioning itself a shuffle. Each task of the stage before an exchange
is a \emph{producer}. It splits its output into $w$ partitions, for example by
a hash of the key, and $w$ is the \emph{width} of the exchange. Each task of
the stage after the exchange is a \emph{consumer}. It reads one or more of
these partitions from every producer. The coordinator assigns the partitions to
consumers after all producers have finished. A task of a scan stage reads some
of the table's data files, or some byte ranges of them.

\paragraph{Coordinator.} The coordinator plans a query, decides which task runs
where and when, and records progress. It runs as an invocation of a function
with 2,048\,MB of memory. It has two layers. The upper layer decides what the
query does next. It is a deterministic state machine, so given the same
sequence of input events, such as task completions, it makes the same
decisions. The lower layer runs the event loop. It sends tasks to workers,
retries tasks that failed because of the environment, such as tasks lost with
their worker, and writes every event that the upper layer receives into the
query's \emph{event log}, a sequence of objects in S3. The lower layer does not
log its own actions, such as task launches and retries, because a coordinator
that replays the log derives them again (\Sref{sec:handoff}).

\paragraph{Workers.} The coordinator runs the tasks of a query on many
\emph{workers} in parallel. A worker is a Lambda sandbox that runs the \sys{}
worker program. Because the memory size of a Lambda function is fixed, this
program is deployed as several functions, one per memory size, and the
coordinator picks the size for each task (\Sref{sec:memory}). The coordinator
starts a worker by invoking the function with a request to serve, and it then
sends the worker many tasks, one after another, without a new invocation for
each task. Sending a task to a running sandbox requires a connection, and
neither sandbox can accept one (\Sref{sec:bg-functions}). The two sides
therefore open the connection as follows. Each side first learns its own
public address with STUN, a standard protocol in which a server reports the
address from which a client's packets arrive. The two sides exchange these
addresses through a \emph{rendezvous table} in Amazon DynamoDB, a key-value
store~\cite{aws-dynamodb}. Both then send UDP packets to each other's address,
which opens a path through the address translation in front of each
sandbox~\cite{ford2005p2p}. Over this path they run QUIC, a protocol for
reliable and encrypted streams over UDP, and each side authenticates the other
with a certificate. A worker accepts new tasks for 13 minutes. This leaves its
running tasks two minutes to finish before the 15-minute limit. A task that is
still running at the limit is lost with its worker, and the coordinator runs it
again elsewhere. Hole punching does not always open a path at the first
attempt, so the coordinator tries the QUIC handshake up to five times, for
2\,s each, and sends the UDP packets again before each attempt. If the
connection cannot be opened, or if a later request to the worker fails, the
coordinator treats the worker as lost and runs its tasks again on other
workers, up to 32 times for one task. After 35 consecutive failures to start a
worker of one memory size, it ends the query with an error.

\paragraph{Inside a worker.} A worker begins when the coordinator invokes the
worker function with a request to serve. The invocation starts the
\emph{supervisor}, the process that manages the sandbox until the invocation
ends. The supervisor opens the direct connection to the coordinator as
described above and advertises what the sandbox offers: its memory minus a
64\,MB reserve for the supervisor itself, its CPU, and its local disk.

Each task arrives with a \emph{grant}: the memory, CPU, and local disk that
the coordinator expects it to need. The memory part is the \emph{memory grant}
(\Sref{sec:memory}). The supervisor admits a task only when its grant fits in
what the running tasks leave free. A worker of 512 or 1,769\,MB therefore runs
one task at a time, and workers of 3,538, 5,307, and 10,240\,MB run up to two,
three, and six, following the CPU that Lambda gives each size
(\Sref{sec:bg-pricing}). The supervisor runs each
admitted task in a child process of its own, with a private directory on the
local disk for spill files, which the supervisor removes when the task ends.
The child reads the task's inputs from S3, runs the plan fragment in
DataFusion, and writes its output to S3. It then reports the location of each
output partition to the supervisor, which forwards the completion to the
coordinator. An output of at most 256\,KB travels inside the report instead of
going through S3. The supervisor also
publishes the sandbox's running time, from which the cost of the query is
computed (\Sref{sec:eval-setup}).

\paragraph{Why a worker serves many tasks.} Other engines on functions invoke a
function once for each task, and the invocation returns the task's result to
the coordinator that made the call. \sys{} instead starts a worker once, keeps
it running, and sends it one task after another over the direct connection. We
chose this design for two reasons. First, a worker reports each finished task
to whichever coordinator is connected to it. When a coordinator reaches its
15-minute limit, its successor connects to the same workers and continues the
query without losing their work (\Sref{sec:handoff}). Second, a worker runs
several tasks at once under one supervisor, so a task that outgrows its memory
is stopped alone, and the sandbox and its other tasks survive. On the 22 TPC-H
queries at scale factor 100, the time and the cost of this design were within
1\% of a design with one invocation per task.

\paragraph{State in S3.} S3 holds everything that a query needs in order to
continue: its source data, its shuffle objects, its results, its event log,
and a small \emph{progress object} that reports the query's state to the
client. The rendezvous table holds only network addresses, and the direct
connections carry only task assignments, completion reports, and status
queries.

\subsection{Life of a Query}
\label{sec:lifecycle}

A query runs as follows.
\begin{enumerate}[leftmargin=*,nosep]
\item The client invokes the coordinator asynchronously with the SQL text and
the definitions of the catalogs that the query may read. The invocation
returns at once. From then on, the client polls the event log and the progress
object every 200\,ms.
\item The coordinator plans the query with DataFusion, which parses the SQL,
optimizes the query, and produces a physical plan. The coordinator cuts this
plan into stages at each exchange. Each stage depends on the stages whose
output it reads. Planning fixes the stages and the exchange keys but not the
width of any exchange. The coordinator decides the width when it launches the
first producer of the exchange, from the bytes that the producers are expected
to write: measured for a producer that has already run, estimated for the
others. The width is at least 16 and at most 4,096. The coordinator records the
plan in the event log.
\item The coordinator starts workers and sends them tasks over the direct
connections.
\item Each task reads its inputs from S3 and runs its plan fragment in
DataFusion. A producer writes its shuffle output to S3 under a name that is
unique to this run of the task, so that two runs never overwrite each other.
It then reports a completion that lists the byte ranges of each shuffle
partition in its output.
\item The coordinator writes each completion report into the event log, and
only then acts on it. When every task of a stage has completed, the coordinator
creates the tasks of the stage that consumes its output. Each new task is told
which shuffle partitions it reads and where they are in S3. The coordinator
then sends these tasks to workers.
\item The last stage writes the result as Arrow files in S3. The coordinator
records the end of the query in the event log, and the client reads the
result.
\end{enumerate}

\subsection{Decisions from Measured Sizes}
\label{sec:adaptive}

A finished stage reports the exact sizes of its outputs. The coordinator uses
these sizes in two ways before it launches later stages.

\paragraph{Consumer tasks.} When the producers of an exchange finish, the
coordinator knows the size of every shuffle partition. It then forms the
consumer tasks. A task may read several small partitions, so that all tasks
read about the same amount of data. A single partition may also be too large
for one task. This happens when many rows share one key. If the stage is an
inner join, the coordinator splits such a partition across several tasks.
Every producer wrote its own piece of the partition, and each task gets some
of these pieces from the larger join input. Each task reads the full partition
of the smaller join input. Every row of the larger input therefore meets every
matching row of the smaller input in exactly one task. If the stage is not an
inner join, a large partition stays in one task.

\paragraph{Broadcast join.} \sys{} decides a broadcast join at two points. When the table statistics
at planning time show that the build input is small, the planner plans the
join as a broadcast from the start. Otherwise \sys{} shuffles both inputs by
the join key, and the coordinator revisits this choice when the build stage
has finished and the probe stage has not yet started. If a join task can hold
the whole measured build output in memory together with its share of the probe
input, the coordinator drops the probe stage and lets the join stage do its
work. In either case each join task reads its share of the probe input
directly from the source tables, loads the whole build output, and joins the
two, and the probe input is not shuffled at all.

\subsection{Three Properties}
\label{sec:properties}

Later sections rely on the following properties of this design. A consumer
reads its producers' output from S3, so it never needs a producer's sandbox to
be alive. A task's description names all of its inputs by their location in
S3, so any sandbox that can read S3 can run the task. A new coordinator that
replays the event log learns which tasks have finished and where their outputs
are. \Sref{sec:handoff} uses the first and the third property to replace a
coordinator in the middle of a query.

\section{Running Within the Limits of Functions}
\label{sec:mechanisms}

\Sref{sec:intro} named three problems that an engine on functions must solve
in order to run large queries. This section describes one mechanism
for each problem: a shuffle layout that keeps each partition in few byte
ranges (\Sref{sec:shuffle}), the containment of memory failures
(\Sref{sec:memory}), and a handoff between coordinators (\Sref{sec:handoff}).
For each mechanism, we state the problem, the design, and what the design
guarantees.

\subsection{A Shuffle with Few Requests}
\label{sec:shuffle}

\paragraph{The problem.} Each producer splits its output into $w$ shuffle
partitions (\Sref{sec:components}). Writing one object per partition would cost
$w$ PUT requests per producer, so the request cost would grow with the width
of the exchange. \sys{} instead writes one object per producer, in which each
shuffle partition is a byte range. A consumer then reads its range from each
producer's object.

This is simple when a producer holds its whole output in memory, because it
can write the partitions one after the other. A large producer cannot hold its
output. It writes its buffers out several times while it runs, and we call each such write a
\emph{flush}. A flush contains rows for many partitions. We call the rows of
one partition in one flush a \emph{segment}. If a producer appended its
flushes to the object in the order in which they occur, the segments of one
partition would be scattered over the object. A consumer would then need one
GET request per flush, so its reads would grow with the number of flushes.

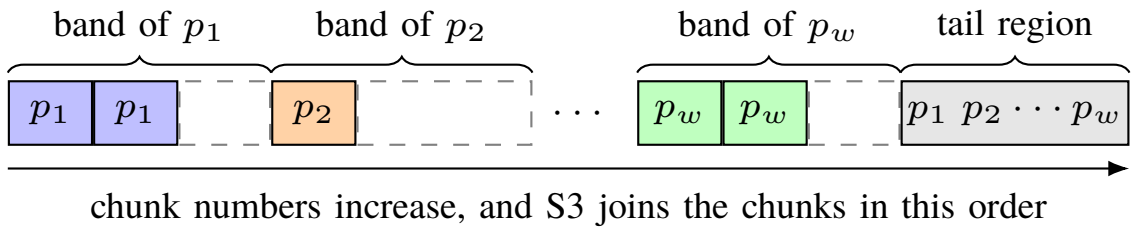
\begin{figure}[t]
\centering
\begin{tikzpicture}[font=\scriptsize,
  part/.style={draw, minimum height=0.42cm, inner sep=0pt, anchor=west},
  gap/.style={draw, dashed, gray, minimum height=0.42cm, inner sep=0pt, anchor=west},
]
\node[part, fill=blue!25, minimum width=0.55cm] (a1) at (0,0) {$p_1$};
\node[part, fill=blue!25, minimum width=0.55cm] (a2) at (a1.east) {$p_1$};
\node[gap, minimum width=0.6cm] (a3) at (a2.east) {};
\node[part, fill=orange!35, minimum width=0.55cm] (b1) at (a3.east) {$p_2$};
\node[gap, minimum width=1.15cm] (b2) at (b1.east) {};
\node[anchor=west] (d) at (b2.east) {$\cdots$};
\node[part, fill=green!25, minimum width=0.55cm] (c1) at ($(d.east)+(0.05,0)$) {$p_w$};
\node[part, fill=green!25, minimum width=0.55cm] (c2) at (c1.east) {$p_w$};
\node[gap, minimum width=0.6cm] (c3) at (c2.east) {};
\node[part, fill=gray!20, minimum width=1.5cm] (t1) at (c3.east) {$p_1\;p_2\cdots p_w$};
\draw[decorate, decoration={brace, amplitude=3pt}] ($(a1.north west)+(0,0.05)$) -- node[above=2pt]{band of $p_1$} ($(a3.north east)+(0,0.05)$);
\draw[decorate, decoration={brace, amplitude=3pt}] ($(b1.north west)+(0,0.05)$) -- node[above=2pt]{band of $p_2$} ($(b2.north east)+(0,0.05)$);
\draw[decorate, decoration={brace, amplitude=3pt}] ($(c1.north west)+(0,0.05)$) -- node[above=2pt]{band of $p_w$} ($(c3.north east)+(0,0.05)$);
\draw[decorate, decoration={brace, amplitude=3pt}] ($(t1.north west)+(0,0.05)$) -- node[above=2pt]{tail region} ($(t1.north east)+(0,0.05)$);
\draw[-{Latex[length=1.4mm]}] ($(a1.south west)+(0,-0.15)$) -- node[below=1pt]{chunk numbers increase, and S3 joins the chunks in this order} ($(t1.south east)+(0,-0.15)$);
\end{tikzpicture}
\caption{The banded layout of one producer's shuffle object. Filled boxes are
uploaded chunks, and dashed boxes are unused chunk numbers, which S3 skips when
it assembles the object. Unless the producer's local disk fills, the rows of
each shuffle partition form at most two contiguous byte runs, one in its band
and one in the tail region.}
\Description{A row of boxes. Each shuffle partition owns a band of chunk numbers
with some chunks filled. A tail region at the end holds the remainders of all
partitions.}
\label{fig:banded}
\end{figure}

\paragraph{Banded layout.} \sys{} uses the chunk numbers of a multipart upload
(\Sref{sec:bg-s3}) to place every segment where it belongs, no matter when it
is flushed. \Fref{fig:banded} shows the layout. With $w$ shuffle partitions,
the writer gives each partition a \emph{band} of
$b = \lfloor 10{,}000/(w+1) \rfloor$ consecutive chunk numbers. Partition $i$,
for $i = 1, \ldots, w$, owns the chunk numbers from $(i-1)b+1$ to $ib$. The
numbers after the last band form the \emph{tail region}. Dividing by $w+1$
rather than by $w$ leaves the tail region at least as many numbers as one band.
For $w = 128$, each band holds 77 chunk numbers, and the tail region starts at
chunk number 9,857.

The writer uploads the rows of a shuffle partition into the partition's band
in chunks. Each chunk takes one of the chunk numbers that the band owns, and a
band owns only $b$ chunk numbers. S3 also requires every chunk to be at least
5\,MB. The writer therefore sets a \emph{minimum chunk size} for each
partition. It starts at 5\,MB and rises as the band fills, up to 32\,MB, so
that the band does not run out of chunk numbers before the producer is done.
The limit of 32\,MB bounds the writer's memory: a chunk is held in memory
while it uploads, and at most two uploads are in flight, so chunk buffers take
at most 64\,MB even on the smallest worker class. A
segment that is at least the minimum chunk size is uploaded directly from
memory as one chunk. A smaller segment is appended to a local file that the
writer keeps for the partition, and this file is uploaded as one chunk when it
reaches the minimum chunk size. When all chunk numbers of the band are used,
the writer uploads no more chunks for that partition, and its rows accumulate
in the local file.

When the producer finishes, the writer uploads the local files of all
partitions into the tail region, in partition order. It treats them as one
byte stream and cuts the stream into chunks of equal size, so a chunk in the
tail region may contain the end of one partition and the start of the next. If
the tail region has too few chunk numbers left for this chunk size, the writer
uses larger chunks. It then completes the multipart upload, and S3 assembles
the object from the chunks in order of their numbers.

The local files hold rows that wait until they can form a chunk of at least
5\,MB. With many partitions, these files can occupy gigabytes of local disk,
which the task also needs for spilling. The writer therefore allows them at
most half of the task's local disk. When a new segment would exceed this
budget, the writer uploads the largest file whose band still has a free chunk
number, and repeats this until the files fit. A file whose band is full cannot
be uploaded in this way. If only such files remain, the writer starts the tail
region early and appends the largest of them to it. From then on, all later
rows of that partition go to the tail region as well, and the partition gains
one extra byte run. A full band should not occur in practice. At width 128, a
band holds 77 chunks, which is between 385\,MB and 2.4\,GB of one partition
from one producer, depending on the chunk size. Only an extremely skewed
partition reaches this.

\paragraph{Why one object per producer.} When a producer writes many
megabytes per partition, one object per partition is a reasonable layout, and
the number of PUT requests is small either way. The banded layout exists for
wide exchanges, where a producer writes far less than 5\,MB per partition.
There the bands keep large partitions contiguous, and the saving in PUT
requests comes from the tail region. A producer with 200\,MB of output at
width 128 has about 1.5\,MB per partition. One object per partition
would cost at least $w$ PUT requests for it, one per partition. One object per
producer costs the PUT requests that 200\,MB of chunks of at least 5\,MB need,
at most about 40, plus one request to create the upload and one to complete
it. The tail region makes this
possible, because it packs the small remainders of all partitions into full
chunks. One object per partition becomes cheaper only above $5\,\text{MB}
\times w$ of output per producer, which is 640\,MB at width 128, and in a
wide exchange most producers are below it.

\paragraph{Guarantee.} A consumer that reads partition $i$ from a producer's
object reads two byte ranges: the band of partition $i$ and the piece of the
tail region that holds the rest of partition $i$. This holds no matter how
many times the producer flushed. The producer's completion report lists these
byte ranges, so the consumer needs no LIST request. The consumer sends one GET
request per byte range. Only a byte range larger than its read buffer is read
with more than one request. An early move of a partition to the tail region
adds one more byte range for that partition, and early moves are rare. On the
write side, every chunk holds at least 5\,MB, so the number of PUT requests of
a producer is bounded by its output size. It does not grow with the width of
the exchange or with the number of flushes.

\subsection{Containing Memory Failures}
\label{sec:memory}

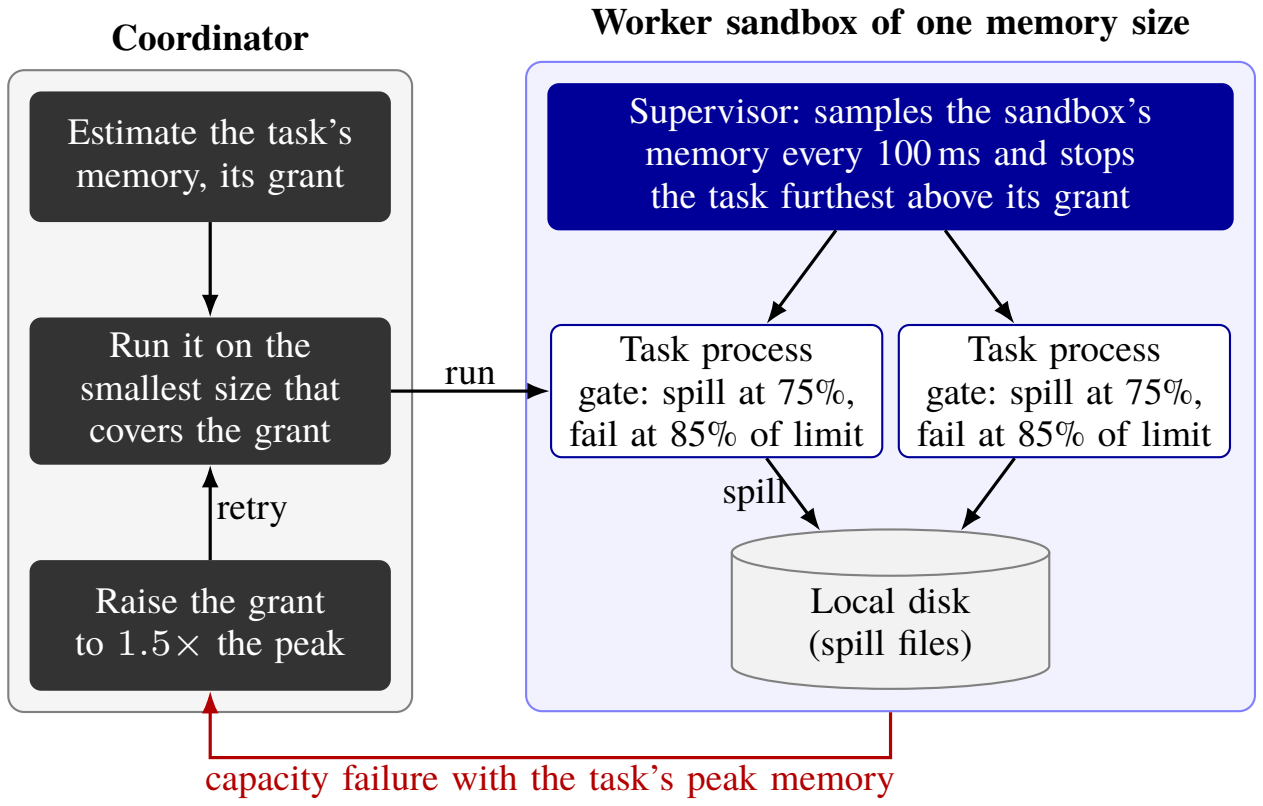
\begin{figure}[t]
\centering
\begin{tikzpicture}[font=\scriptsize,
  cstep/.style={draw=black!80, fill=black!80, text=white, rounded corners=2pt, align=center, inner sep=2.5pt, text width=2.2cm, minimum height=0.85cm},
  task/.style={draw=blue!60!black, fill=white, rounded corners=2pt, align=center, inner sep=2pt, text width=2.05cm},
  arr/.style={-{Latex[length=1.5mm]}, semithick},
  lab/.style={font=\scriptsize, inner sep=1pt, align=center},
]
\node[cstep] (est) at (1.25,0) {Estimate the task's memory, its grant};
\node[cstep] (place) at (1.25,-1.55) {Run it on the smallest size that covers the grant};
\node[cstep] (floor) at (1.25,-3.1) {Raise the grant to $1.5\times$ the peak};
\draw[arr] (est) -- (place);
\draw[arr] (floor) -- node[lab, right]{retry} (place);
\node[draw=blue!60!black, fill=blue!60!black, text=white, rounded corners=2pt, align=center, text width=4.35cm, inner sep=2.5pt] (sup) at (5.75,0) {Supervisor: samples the sandbox's memory every 100\,ms and stops the task furthest above its grant};
\node[task] (ta) at (4.6,-1.55) {Task process\\ gate: spill at 75\%,\\ fail at 85\% of limit};
\node[task] (tb) at (6.9,-1.55) {Task process\\ gate: spill at 75\%,\\ fail at 85\% of limit};
\node[draw=gray, fill=gray!10, cylinder, shape border rotate=90, aspect=0.25, align=center, inner sep=2pt, minimum width=2.1cm] (disk) at (5.75,-3.1) {Local disk\\ (spill files)};
\draw[arr] (sup) -- (ta);
\draw[arr] (sup) -- (tb);
\draw[arr] (ta) -- node[lab, left]{spill} (disk);
\draw[arr] (tb) -- (disk);
\begin{scope}[on background layer]
\node[draw=gray, fill=gray!8, rounded corners=3pt, fit=(est)(place)(floor), inner sep=4pt] (cbox) {};
\node[draw=blue!50, fill=blue!5, rounded corners=3pt, fit=(sup)(ta)(tb)(disk), inner sep=4pt] (wbox) {};
\end{scope}
\node[font=\scriptsize\bfseries, anchor=south] at (cbox.north) {Coordinator};
\node[font=\scriptsize\bfseries, anchor=south] at (wbox.north) {Worker sandbox of one memory size};
\draw[arr] (place.east) -- node[lab, above]{run} (ta.west);
\draw[arr, red!70!black] (wbox.south) -- ++(0,-0.3) -| node[lab, pos=0.25, below, text=red!70!black]{capacity failure with the task's peak memory} (floor.south);
\end{tikzpicture}
\caption{Containment of memory failures. Each task runs in its own process
with a gate on its resident memory. The supervisor stops a task when the
sandbox runs short of memory. A capacity failure reports the task's peak
memory, from which the coordinator sizes the retry.}
\Description{On the left, the coordinator estimates a grant, runs the task on
the smallest worker size that covers it, and after a capacity failure raises
the grant and retries. On the right, a worker sandbox holds a supervisor, two
task processes with memory gates, and a local disk for spill files.}
\label{fig:memory}
\end{figure}

\paragraph{The problem.} A task's memory must be chosen before the task runs,
and a sandbox that exceeds its memory is ended with all of its tasks
(\Sref{sec:bg-functions}). \sys{} therefore needs to do three things. It must choose
a memory size for each task from an estimate. It must turn a task that
outgrows its memory into a failure of that task alone, with enough information
to size the next run. It must then run the task again on a larger sandbox.
\Fref{fig:memory} shows how these parts fit together.

\paragraph{Grants, limits, and pools.} Three amounts of memory matter for a
task. The first is its \emph{memory grant}. This is the coordinator's estimate
of what the task needs, and a worker admits the task only if the grant fits in
the memory that its other tasks leave free (\Sref{sec:components}). The second
is the \emph{memory limit} of the worker. This is the memory of the sandbox
minus the 64\,MB reserve of the supervisor, and all tasks of the worker share
it. A task may use more than its grant, as long as the worker as a whole stays
under the limit. The third is the task's \emph{memory pool}. The pool is a
budget that DataFusion keeps for the task. Before an operator allocates memory
for its state, such as a hash table or a sort buffer, it must reserve the same
amount from this budget. \sys{} sets the budget to 90\% of the task's grant.
When the budget is used up, an operator that can spill writes part of its
state to local disk and continues, and any other operator fails with an error.
The memory that operators reserve therefore never exceeds the grant.

The danger is the memory that the pool does not track. Decoding Parquet,
buffering network reads, and the memory allocator itself all use memory that
no operator reserves. \Sref{sec:eval-mechanisms} shows that most scan tasks in
our runs reserved nothing from the pool while their process held hundreds of
megabytes. This untracked memory can push the worker over its limit, and then
Lambda ends the sandbox with every task in it. \sys{} closes this gap with two
layers.

\paragraph{Resident-memory gate.} The pool decides whether an operator may
grow by counting only the memory that operators have reserved. \sys{} adds a
second input to this decision: the memory that the task process actually uses.
The operating system reports this amount as the process's \emph{resident
memory}, and it includes every allocation, reserved or not. Whenever an
operator asks the pool for memory, \sys{} reads the resident memory, at most
once every 50\,ms, and compares it with the worker's memory limit. Two
thresholds apply. Above 75\% of the limit, the pool refuses the operators that
can spill, so they write state to disk and free memory. Above 85\% of the
limit, the pool refuses every operator, and the task fails with an error that
names the five operators that hold the most pool memory. The coordinator
treats this error as a capacity failure, a class that we define below. We
chose 75\% because no task in the records of \Sref{sec:eval-mechanisms} ever
reached it, so the gate does not act in normal running. We chose 85\% because
above it the next allocation may already end the sandbox, and a failure with a
clear error is the better outcome.

\paragraph{Supervisor.} The gate reads resident memory only every 50\,ms, so
a fast burst of allocations can get past it. The second layer is the
supervisor of the worker (\Sref{sec:components}), which catches what the gate
misses. It does so in two ways. First, each task runs in its own child
process, and the operating system limits the \emph{address space} of this
process. The address space is the total memory that a process has asked the
operating system for. It is much larger than the resident memory, because the
memory allocator and the thread stacks reserve large regions that they never
touch. The limit is therefore set well above the sandbox's memory, at the
worker's memory limit plus 8\,GB plus 640\,MB per CPU core. It cannot catch
slow growth, but it catches a single huge allocation, such as a hash table
that asks for several gigabytes at once. That allocation fails inside the
child, and the child aborts. Second, the supervisor samples the resident
memory of the whole sandbox every 100\,ms. When the sandbox comes close to its
memory, the supervisor stops the task whose memory is furthest above its
grant. We call this an \emph{eviction}. A task above its grant holds memory
that the coordinator did not plan for, and this rule stops the task that holds
the most of it. In both cases the child dies and the supervisor
survives. It reports how the child ended, the child's peak resident memory,
and the sandbox's peak resident memory, even when the child itself reported
nothing.

The supervisor sorts each death into one of three classes. A \emph{capacity
failure} is a death that more memory for this task would probably have
avoided: the child aborted after a failed allocation, the kernel's
out-of-memory killer ended it, or the supervisor evicted it while it was alone
in the sandbox or above its grant. \emph{Worker pressure} is an eviction of a
task that stayed within its grant while other tasks shared the sandbox. The
other tasks used the memory, so this task needs no more. A \emph{fault} is a
death that more memory would not fix, such as a segmentation fault, a bus
error, or an illegal instruction.

\paragraph{Sizing and retry.} The five worker classes of
\Sref{sec:components} have 512, 1,769, 3,538, 5,307, and 10,240\,MB of memory,
and they run at most 1, 1, 2, 3, and 6 tasks at once. Lambda bills a sandbox
for all of its memory, and the tasks of one sandbox share its network
bandwidth. The coordinator therefore gives each task the smallest class that
it expects to fit.

Before it launches a task, the coordinator estimates the task's peak memory,
and this estimate becomes the task's grant. For a task that scans a table, the
estimate is 1.5 times the bytes that the task reads from storage, and at least
846\,MB. This minimum is the 99th percentile of the memory that scan tasks
held in our deployment. For a task that reads shuffle input, the estimate is
four times the stored size of the input, and at least 128\,MB. When the
producers reported a larger in-memory size for this input, the estimate uses
that size instead. A task that keeps state for each input row, such as the
build side of a hash join or a grouped aggregate, adds a number of bytes per
input row. The coordinator derives this number from the column types in the
plan, or uses 105 bytes when the types do not fix the size of the state. The
estimate errs toward too much memory, because a grant that is too small costs
a failed run and a retry. The coordinator places the task on the smallest
class whose memory covers the grant. If no class covers it, the task runs on
the 10,240\,MB class.

When a task dies of a capacity failure, the coordinator raises its grant for
the next run to 1.5 times the larger of two values: the task's observed peak
memory and the threshold at which it was stopped. It then runs the task again
on the smallest class that covers the new grant. After worker pressure or a
fault, the retry keeps the task's grant.

Of these parts, the gate and the memory estimates are specific to DataFusion.
The gate acts through DataFusion's memory pool, and the estimates read its
physical plan. The per-task processes, the supervisor, and the retry sized
from the measured peak use only the operating system and S3, and they do not
depend on the engine that runs inside the task process.

\paragraph{Guarantee and boundary.} When the gate or the supervisor catches a
task that outgrows its memory, only that task fails. It fails with its peak
memory attached, and the sandbox survives to run other tasks. The retry
succeeds when a larger class exists and the task fits in it. The limit of this
mechanism is the largest class: a task that needs more than 10,240\,MB fails
on every retry. Most operators never reach this limit, because they spill to
disk when memory runs out. The hash join cannot spill. It must hold the whole
build input of its partition in memory, so a join task whose build partition
is larger than the largest class can never complete. \sys{} handles this case
at planning time. When the build input of a hash join is too large for the
largest class, the coordinator replaces the hash join with a sort-merge join,
which sorts both inputs and can spill. \Sref{sec:eval-10tb} reports one TPC-H
query that needed this at 10\,TB.

\subsection{Outliving the Coordinator's Time Limit}
\label{sec:handoff}

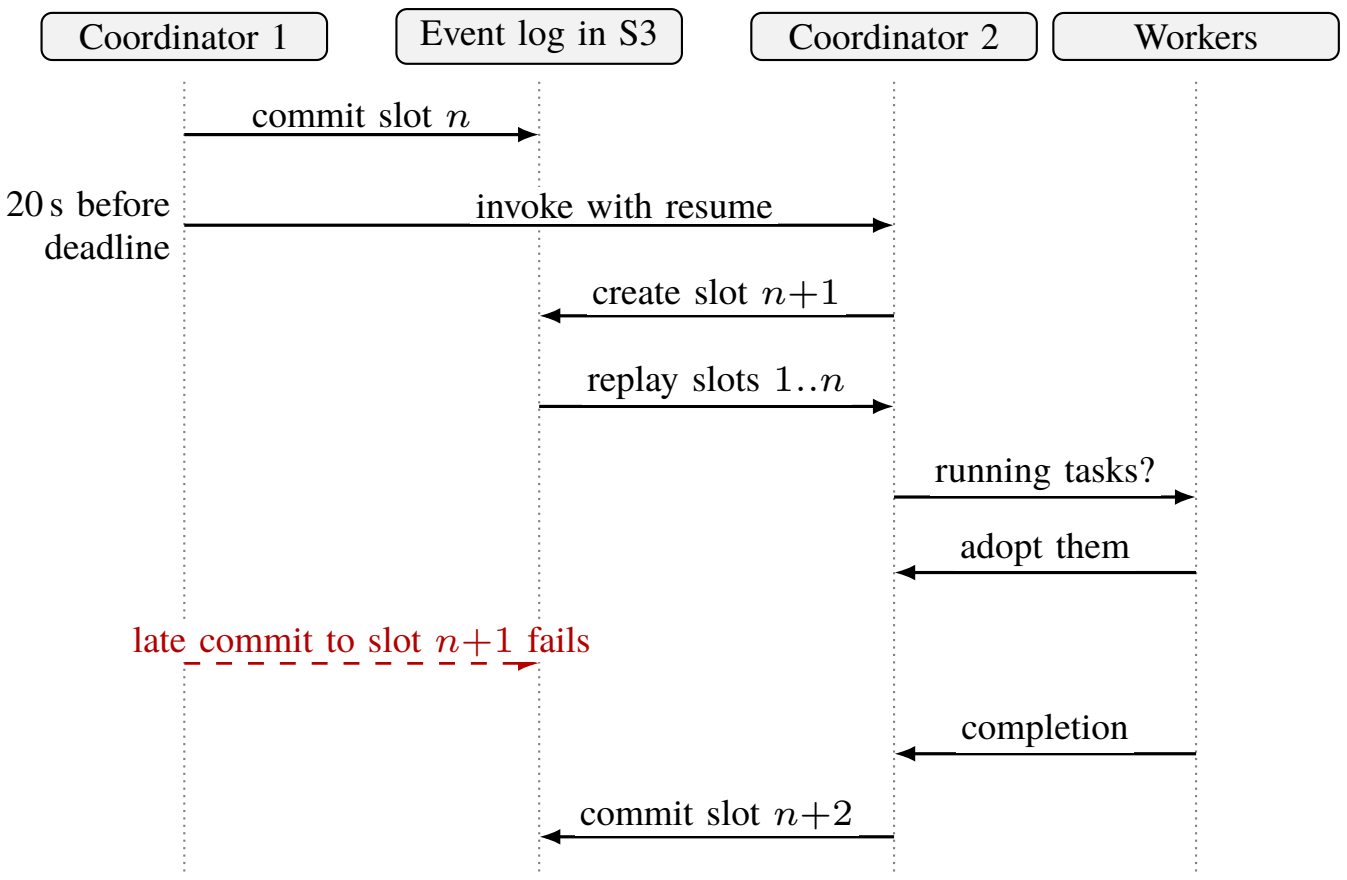
\begin{figure}[t]
\centering
\resizebox{\columnwidth}{!}{%
\begin{tikzpicture}[font=\scriptsize,
  head/.style={draw, rounded corners=2pt, fill=gray!10, align=center, inner sep=2pt, text width=1.75cm},
  msg/.style={-{Latex[length=1.4mm]}, semithick},
  lab/.style={font=\scriptsize, inner sep=1pt, fill=white},
]
\foreach \x/\n/\t in {0.9/c1/Coordinator~1, 3.25/log/Event log in S3, 5.6/c2/Coordinator~2, 7.6/w/Workers} {
  \node[head] (\n) at (\x,0) {\t};
  \draw[gray, densely dotted] (\x,-0.3) -- (\x,-5.55);
}
\draw[msg] (0.9,-0.65) -- node[lab, above]{commit slot $n$} (3.25,-0.65);
\draw[msg] (0.9,-1.25) -- node[lab, above, pos=0.62]{invoke with resume} (5.6,-1.25);
\node[lab, anchor=east, align=right] at (0.85,-1.25) {20\,s before\\ deadline};
\draw[msg] (5.6,-1.85) -- node[lab, above]{create slot $n{+}1$} (3.25,-1.85);
\draw[msg] (3.25,-2.45) -- node[lab, above]{replay slots $1..n$} (5.6,-2.45);
\draw[msg] (5.6,-3.05) -- node[lab, above]{running tasks?} (7.6,-3.05);
\draw[msg] (7.6,-3.55) -- node[lab, above]{adopt them} (5.6,-3.55);
\draw[msg, red!70!black, dashed] (0.9,-4.15) -- node[lab, above, text=red!70!black]{late commit to slot $n{+}1$ fails} (3.25,-4.15);
\draw[msg] (7.6,-4.75) -- node[lab, above]{completion} (5.6,-4.75);
\draw[msg] (5.6,-5.3) -- node[lab, above]{commit slot $n{+}2$} (3.25,-5.3);
\end{tikzpicture}}
\caption{A coordinator handoff. Coordinator~1 commits, closes its connections
without stopping the workers' tasks, and invokes its successor.
Coordinator~2 claims the next log slot, rebuilds its state by replaying the
log, and adopts the tasks that are still running. Any later commit by
Coordinator~1 targets a slot that already exists and fails.}
\Description{A sequence diagram with four lifelines: coordinator 1, the event
log, coordinator 2, and the workers. Coordinator 2 claims slot n+1, replays the
log, adopts the running tasks, and commits slot n+2. A late commit by
coordinator 1 fails.}
\label{fig:handoff}
\end{figure}

\paragraph{The problem.} A coordinator runs inside one invocation of 15
minutes, so a long query needs a chain of coordinator invocations, each
continuing where the previous one stopped. A simpler design
would replace the direct connections between the coordinator and the workers
with a message queue, which keeps the tasks and their results. Such a design
would still need this chain, because the coordinator that sends the tasks and
reads their results is itself a function that ends after 15 minutes. It would also cost more,
because a queue service charges for every message, and it would require
permissions for an additional cloud service. Two
coordinators of one query can
be alive at the same time, for example during a handoff, and only one of them
may write to the event log. A task may also run more than once, and its
repeated runs must not change the answer. \Fref{fig:handoff} shows a handoff.

\paragraph{Event log.} The event log records everything that has happened in
a query: the plan, each task completion, and the other events of
\Sref{sec:components}. It is stored in S3 as a sequence of numbered objects,
slot 1, slot 2, and so on. The coordinator collects new events and writes them
as the next slot in one conditional write (\Sref{sec:bg-s3}), which fails if
that slot already exists. We call this write a \emph{commit}. Because a slot is written in one request, a
reader sees either the whole commit or nothing of it. The coordinator acts on
an event only after it has committed the event, so no decision ever rests on
an event that a successor could not see.

The log holds events, not the coordinator's state. A new coordinator rebuilds
the state by reading the slots in order and feeding the events to the upper
layer. The upper layer is deterministic (\Sref{sec:components}), so it reaches
the same decisions as its predecessor, with the same ids, and arrives at the
same set of tasks that still need to run. The log does not record which worker
is running which task. That is the state of the lower layer, and the new
coordinator recovers it by asking the workers, as described under the handoff
below.

\paragraph{Fence.} A new coordinator must make sure that its predecessor can
no longer write to the log. It does this by taking the next slot for itself.
It lists the log to find the newest slot and then creates the slot after it.
If another coordinator creates that slot first, the new coordinator tries the
following one. From the moment the
new coordinator holds a slot, the next commit of the old coordinator targets a
slot that already exists. That conditional write fails, and the old
coordinator learns that a successor has replaced it. It stops without
committing anything further. At any time, therefore, only one coordinator can
commit, and the log never forks.

\paragraph{Handoff.} Twenty seconds before the deadline of its invocation, a
coordinator stops making new decisions. It commits all events that it has not
yet committed. It then closes its connections to the workers. The workers are
not affected by this: their tasks keep running, and a task that finishes keeps
its completion report until a coordinator asks for it. Finally, the old
coordinator invokes the coordinator function once more, with the id of the
query and a request to resume it, and exits.

The new coordinator first fences the log and replays it, as described above.
After the replay it knows which tasks have completed and which tasks are still
needed. It then looks up the addresses of the workers in the rendezvous table,
connects to each of them, and asks which tasks the worker is running. These
tasks continue, and their reports now go to the new coordinator. Only a needed
task that no worker is running is started again.

\paragraph{Outputs that tolerate repetition.} The same task can run more than
once: a run may fail and be retried, or a new coordinator may start a run
while an old run is still going. Two runs of one task must never write to the
same S3 object, because a consumer could then read a mix of both. Each run
therefore writes its output to an object with a unique name that includes the
run's own id. The coordinator keeps track of
one run per task. It accepts the completion report of that run and records it
in the event log, and it ignores the reports of any other run of the same
task. A consumer reads only the object and byte ranges that the accepted
report lists. The objects of the other runs are never read, and an S3
lifecycle rule deletes all shuffle objects one day after they are written.

\paragraph{Guarantee.} Every coordinator acts on a state that
matches the committed log, and every consumer reads the output of exactly one
successful run of each producer. A handoff, a retry, or a lost worker can
therefore change the cost of a query but not its answer.

\section{Table Formats}
\label{sec:formats}

A general engine must read tables in the formats in which they are stored.
\sys{} separates the format of a table from the rest of the engine through a
catalog interface. This section describes the interface and the Iceberg
reader. At Eon, the same interface also reads the company's database backups
in their own format, where they are stored. Eon's backup service uses this to
restore selected records of a database. A user writes a SQL query against a
backup, and the service submits it to \sys{} through a control interface.
\sys{} runs the query in the region of the backup and writes the result to an
S3 bucket that the user chooses, so only the result rows leave that region.
Eon's managed data lake also offers \sys{} as a SQL engine for its Iceberg
tables.

\subsection{The Catalog Interface}
\label{sec:catalog-interface}

A catalog tells the engine which tables exist and how to read them. \sys{}
uses DataFusion's catalog interfaces for this, so a format that already works
with DataFusion needs little extra work. The interfaces form three levels. A
catalog provider lists its schemas, a schema provider lists its tables, and a
table provider describes one table: its columns and how to scan it. For a scan
to run as parallel tasks on workers, \sys{} asks three more things of a table
provider.
\begin{itemize}[leftmargin=*,nosep]
\item It must divide the scan into independent \emph{groups}, for example one
group per data file or per byte range of a file. The coordinator runs each
group as one task.
\item It must produce, for any single group, a plan that reads only that
group. The description of a task then names only its own files, so its size
does not grow with the size of the table.
\item It must report an upper bound on the bytes that each group reads. The
coordinator uses this bound to estimate the memory of scan tasks
(\Sref{sec:memory}).
\end{itemize}
Dividing the scan into groups happens in the coordinator, and reading the data
happens in the tasks.

\subsection{Iceberg Tables}
\label{sec:iceberg}

\sys{}
finds Iceberg tables through a REST catalog or through the AWS Glue catalog.
Its scan packs data files into groups by size. It applies the deletion vectors
of Iceberg version 3, which mark deleted rows by their position in a data file.

\section{Evaluation}
\label{sec:evaluation}

We compare \sys{} with Athena on TPC-H at 100\,GB and 1\,TB
(\Sref{sec:eval-tpch}), split the queries into short and long ones
(\Sref{sec:eval-short-long}), run the workload at 10\,TB
(\Sref{sec:eval-10tb}), and compare coverage with other engines on functions
(\Sref{sec:eval-faas}). We then test the mechanisms of \Sref{sec:mechanisms}
(\Sref{sec:eval-mechanisms}).

\subsection{Setup}
\label{sec:eval-setup}

\paragraph{Deployment.} All runs were made on AWS. The coordinator is a
function with 2,048\,MB. Workers use the five size
classes of \Sref{sec:memory}, run on ARM processors, and have 10,240\,MB of
local disk each. At most 512 tasks run at once.

\paragraph{Workload.} We use the 22 queries of TPC-H~\cite{tpch} at scale
factors 100, 1,000, and 10,000, which correspond to about 100\,GB, 1\,TB, and
10\,TB of raw data. We generated the data with tpchgen 3.0.0, an open-source
TPC-H data generator, and stored it as Iceberg tables of Parquet files in S3. At
scale factor 10,000, the tables hold \SFtkRowsBillion{} billion rows in
\SFtkDataTiB{}\,TB of compressed Parquet, in data files of about 1\,GB each.
The client submits the queries one at
a time and measures the wall time of each query from submission until the
result is available. The total time of a workload is the sum of its 22 wall
times.

\paragraph{Athena.} Amazon Athena (engine version 3) is the main baseline. We
chose it because it is the service that a user would run instead of \sys{}.
Like \sys{}, it needs no cluster, charges nothing while idle, and reads the
same Iceberg tables in place. We disabled Athena's reuse of
earlier results. We ran each workload
on Athena twice and report the second run. At scale factor 1,000, the first run
took \SFkAthWallRunOne{}\,s in total and the second \SFkAthWall{}\,s, so this
choice favors Athena. Both engines returned the same answers on all 22
queries.

\paragraph{Cost accounting.} We price both engines with one table of public
list prices for the region us-east-1 (\Sref{sec:background}). Athena's cost is
its charge for the bytes that a query scanned. Athena reads S3 on the user's
behalf, and S3 bills those requests to the user separately. Athena does not
report them per query, so our figure for Athena omits them and is a lower bound
on Athena's full cost. For \sys{}, the cost is the sum over all sandboxes of
memory times running time at the function price, plus function invocations and
all S3 requests. \sys{} computes this cost after the query from the event log
and from usage counters that each sandbox publishes. At scale factors 1,000
and 10,000, the computed running time of the workers agreed within 2\% with
the billed duration that AWS reports in CloudWatch, its monitoring service.

\subsection{Cost and Time against Athena}
\label{sec:eval-tpch}

\begin{table}[t]
\caption{TPC-H, all 22 queries, run one at a time. Cost is the total for the
workload in US dollars. Time is the sum of the 22 wall times in seconds.}
\label{tab:tpch}
\small
\setlength{\tabcolsep}{4pt}
\begin{tabular}{@{}rrrrrrr@{}}
\toprule
& \multicolumn{3}{c}{Cost (USD)} & \multicolumn{3}{c}{Time (s)} \\
\cmidrule(lr){2-4}\cmidrule(l){5-7}
Scale & \sys{} & Athena & ratio & \sys{} & Athena & ratio \\
\midrule
100 & \SFhQqUsd & \SFhAthUsd & \SFhCostRatio & \SFhQqWall & \SFhAthWall & \SFhWallRatio \\
1,000 & \SFkQqUsd & \SFkAthUsd & \SFkCostRatio & \SFkQqWall & \SFkAthWall & \SFkWallRatio \\
10,000 & \SFtkQqUsd & \SFtkAthUsd & \SFtkCostRatio & \SFtkWall & \SFtkAthWall & \SFtkWallRatio \\
\bottomrule
\end{tabular}
\end{table}

\Tref{tab:tpch} summarizes the three scales. \sys{} completed all 22 queries at
each scale.

\begin{figure}[t]
\centering
\includegraphics[width=0.92\columnwidth]{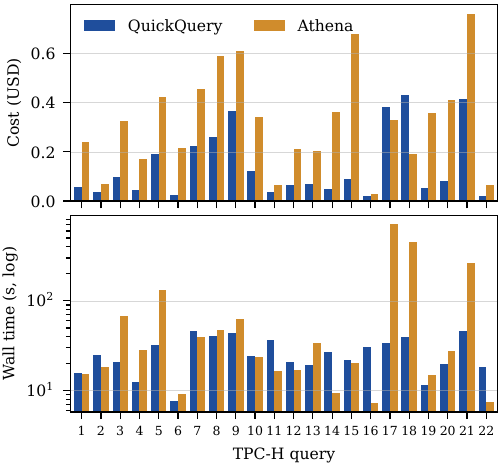}
\caption{TPC-H at scale factor 1,000. Top: cost per query. Bottom: wall time
per query, on a logarithmic scale.}
\Description{Two bar charts over the 22 TPC-H queries. QuickQuery costs less
than Athena on all queries except 17 and 18. QuickQuery is faster on queries 3,
4, 5, 6, 8, 9, 13, 17, 18, 19, 20, and 21, and Athena is faster on the others.}
\label{fig:sf1000}
\end{figure}

\paragraph{Scale factor 1,000.} \Fref{fig:sf1000} shows each query at this
scale. \sys{} cost \SFkQqUsd{} for the workload, against \SFkAthUsd{} for
Athena, a ratio of \SFkCostRatio. It was cheaper on \SFkCheaper{} of the 22
queries. Its total time was \SFkQqWall{}\,s, against \SFkAthWall{}\,s for
Athena, a ratio of \SFkWallRatio. \sys{} was faster on \SFkFaster{} queries:
Q3, Q4, Q5, Q6, Q8, Q9, Q13, Q17, Q18, Q19, Q20, and Q21. Athena took 707\,s
on Q17 and 449\,s
on Q18, while \sys{} took \SFkQSeventeenWall{}\,s and
\SFkQEighteenWall{}\,s. These two queries account for \SFkQSevEightGap{}\,s of
the difference in total time. The two engines scanned similar amounts of data.
\sys{} read \SFkByteRatio{} times Athena's bytes in total, and on
\SFkByteWithin{} queries its bytes were within 4\% of Athena's. On Q17 and Q18
it read \SFkByteQSeventeen{} and \SFkByteQEighteen{} times as much, and these
are also the two queries on which it cost more than Athena.

\paragraph{Scale factor 100.} We ran the workload three times on \sys{} and
report, for each query, the median of the three runs. \sys{} cost
34\% of Athena's price, and
its total time was \SFhWallRatio{} times Athena's. Every query took Athena at
most \SFhAthMaxWall{}\,s at this scale, so all of them are short in the sense
of \Sref{sec:eval-short-long}.

\subsection{Short and Long Queries}
\label{sec:eval-short-long}

We classify the queries at scale factor 1,000 by Athena's time, because Athena
is the serverless service that a user would run today. We call a query \emph{short} when
Athena answered it in under 30\,s and \emph{long} otherwise.
\Tref{tab:shortlong} shows the result. \sys{} was faster on
\SFkShortQqFaster{} of the \SFkShortN{} short queries and on
\SFkLongQqFaster{} of the \SFkLongN{} long queries. At this scale, no query
finished in less than \SFkQqMinWall{}\,s on \sys{}. A short query pays this fixed time in full,
while a long query hides it behind the parallel work of many workers.

\begin{table}[t]
\caption{Short and long queries at scale factor 1,000. A query is short when
Athena answered it in under 30\,s. Times are sums of wall times in seconds.}
\label{tab:shortlong}
\small
\setlength{\tabcolsep}{3pt}
\begin{tabular}{@{}lrrrr@{}}
\toprule
Class & Queries & \sys{} faster & \sys{} time & Athena time \\
\midrule
Short & \SFkShortN & \SFkShortQqFaster & \SFkShortQqWall & \SFkShortAthWall \\
Long & \SFkLongN & \SFkLongQqFaster & \SFkLongQqWall & \SFkLongAthWall \\
\bottomrule
\end{tabular}
\end{table}

\subsection{Scale Factor 10,000}
\label{sec:eval-10tb}

\begin{figure}[t]
\centering
\includegraphics[width=0.76\columnwidth]{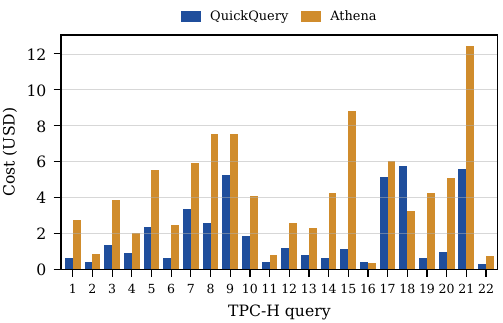}
\caption{TPC-H at scale factor 10,000: cost per query of \sys{} and of
Athena.}
\Description{A bar chart over the 22 TPC-H queries. QuickQuery costs less than
Athena on 20 queries. It costs more on queries 16 and 18.}
\label{fig:sf10000}
\end{figure}

\sys{} completed all 22 queries over \SFtkRowsBillion{} billion rows for
\SFtkQqUsd{} in total. The longest query took \SFtkMaxWall{}\,s, which is
below the 15-minute limit of one invocation. Athena cost \SFtkAthUsd{} and
took \SFtkAthWall{}\,s for the workload. \sys{} cost 45\% of
Athena's price and took 13\% of its time. \Fref{fig:sf10000}
shows the cost of each query. \sys{} is cheaper than Athena on
\SFtkCheaper{} of the 22 queries.

Q18 is the one query whose plan needs the sort-merge join of
\Sref{sec:memory}. It builds a hash table over about 234 million rows for a
semi join, and this table does not fit in the largest size class.

\subsection{Other Engines on Functions}
\label{sec:eval-faas}

\begin{table}[t]
\caption{TPC-H queries that engines on functions report at about 1\,TB (scale
factor 1,000) and 10\,TB (scale factor 10,000), from each paper, and whether
we found public code.}
\label{tab:faas}
\small
\setlength{\tabcolsep}{3pt}
\begin{tabular}{@{}llll@{}}
\toprule
Engine & 1\,TB & 10\,TB & Code \\
\midrule
Starling~\cite{perron2020starling} & 19 of 22 & 12 of 22 & no \\
Lambada~\cite{muller2020lambada} & Q1, Q6 & Q1, Q6 & no \\
Skyrise~\cite{bodner2025skyrise} & Q1, Q6, Q12 & Q1, Q6 & yes \\
Spark on Lambda~\cite{wawrzoniak2024offtheshelf} & none$^{*}$ & none & no \\
\sys{} & 22 of 22 & 22 of 22 & in production$^{\dagger}$ \\
\bottomrule
\end{tabular}

\smallskip
\footnotesize $^{*}$\,It ran all 22 queries at 100\,GB with 32 workers.
$^{\dagger}$\,Deployed at Eon. Its code is not public.
\end{table}

\Tref{tab:faas} lists the TPC-H queries that each engine on functions reports
at 1\,TB and 10\,TB. Starling ran all queries except Q11, Q21, and Q22 at
1\,TB. The papers used different years,
regions, prices, and data layouts, so we compare coverage and not cost or time.
Only Skyrise has public code. Its paper describes a compiler from SQL to
physical plans~\cite{bodner2025skyrise}. The public code has no SQL front
end, and each TPC-H query in it is a hand-written physical plan. We did not
run any of these engines next to \sys{}.

\subsection{Mechanisms}
\label{sec:eval-mechanisms}

\paragraph{Memory that the pool does not see.} We extracted the task records of
\MemQueries{} queries that ran on our deployment. They come from several
workloads and hold \MemRows{} task records: \MemScanN{} scan tasks,
\MemShuffleN{} tasks that read shuffle input, \MemFinalN{} tasks that produce
final results, and \MemSpilledN{} task that spilled to disk. Each record holds
the pool peak of the task and the peak resident memory of its process. Among
the scan tasks,
\MemScanZeroPct\% reported a pool peak of zero while their process held at
least 200\,MB. Over all scan tasks, the median memory outside the pool was
\MemScanNonPool\,MB. On the 512\,MB class, this alone would be 82\% of the
sandbox. Among the tasks that read shuffle input, the median was
\MemShuffleNonPool\,MB. A limit on the pool alone therefore cannot prevent the
end of a sandbox. The median peak resident memory of a task was
\MemScanRssFrac\% of its memory limit for scan tasks and \MemShuffleRssFrac\%
for tasks that read shuffle input. Only \MemOverSeventy{} of the \MemRows{}
tasks reached 70\% of their limit, and the highest reached \MemMaxRssFrac\%.

\paragraph{A capacity failure and its retry.} An earlier run of Q9 at scale
factor 10,000, separate from the workload run of \Tref{tab:tpch}, shows the
retry path end to end. Its join stage has 253 tasks. The coordinator
estimated their memory from the input sizes and placed all of them on the
1,769\,MB class. The estimate was too low: every task grew past its grant
while it built its hash table. The supervisor evicted each task and reported
the peak memory it had reached. The coordinator classified each eviction as a
capacity failure, raised the grant to 1.5 times the peak, and ran the task
again on the 3,538\,MB class. All 253 tasks completed on their second run.
This run finished in 599\,s and cost \$5.36. It also shows the
limit of the supervisor. A hash table can grow by several hundred megabytes
between two 100\,ms samples, and 107 sandboxes of the 1,769\,MB class ran out
of memory before the supervisor could evict a task. Lambda ended these
sandboxes. The coordinator treated each one as a lost worker and ran its tasks
again. These losses cost time and money, but the query completed. In contrast,
retries are rare in the task records above. Of the \MemRows{} tasks, 4
completed on their second run, and all others completed on their first.

\paragraph{Worker size and bandwidth.} \Sref{sec:memory} places each task on the
smallest size class that covers its grant. The reason is that a larger class
does not give a task more bandwidth. Under the default bandwidth limit of
\Sref{sec:bg-functions}, every Lambda sandbox reads S3 at the same rate,
whatever its memory. In a test of single sandboxes reading from S3,
every size from 1,024 to 10,240\,MB reached a median of \NetMedian\,MB/s, which
matches the documented limit of 625\,Mbit/s. A sandbox that runs three tasks
therefore gives each task one third of this rate. We measured the effect with
Q6 at scale factor 10,000. In the first configuration, its tasks ran on
5,307\,MB workers with three tasks each. In the second, they ran on 1,769\,MB
workers with one task each. Each task had the same memory grant in both. The
first configuration cost \SmallCheaperX{} times as much as the second.

\paragraph{Shuffle requests.} We compared the banded layout of
\Sref{sec:shuffle} with the simplest layout, in which a producer writes its
chunks in the order in which they are produced. In that layout the chunks of
one partition are scattered through the producer's object, and a consumer
needs one GET per chunk. In the banded layout they are adjacent, and a
consumer reads two byte ranges per producer. We ran 21 TPC-H queries at scale factor
100 with each layout. The banded layout made 205,367 GET requests for
shuffle reads against 3,209,125 for the simple layout, a reduction of 93.6\%,
and 67.5\% fewer shuffle PUT requests. The cost of the engine itself, which
excludes reading the source data and writing the results, was 48.6\% lower.

\paragraph{Handoff.} A coordinator hands off to a successor when it nears the
end of its 15-minute invocation (\Sref{sec:handoff}). No query of the benchmark
ran that long, so we tested the handoff by forcing it. We ran Q7 at scale
factor 1,000 and made the coordinator hand off 60\,s after the query started.
The successor started, read the event log, and took over all 8 running workers
within 1.0\,s. It then finished the query. The query ran 886 tasks. The event
log shows that each task ran exactly once: 756 tasks finished under the first
coordinator and 130 under the successor. The query took 80\,s with the handoff
and 74\,s without it, so the handoff cost 6\,s.

\subsection{Discussion: Functions, Containers, and Athena}
\label{sec:eval-discussion}

A function costs more per hour of compute than a container, and it is billed
by the millisecond. One virtual CPU costs
\LambdaVcpuHour{} per hour on Lambda and \FargateVcpuHour{} per hour on AWS
Fargate, which runs containers without a cluster that the user
manages~\cite{aws-lambda-pricing,aws-fargate-pricing}. The function costs
\SubstratePriceRatio{} times as much per hour. Fargate bills a container for at
least one minute, so the function is still cheaper for work that takes seconds.
For a query that runs for minutes on every worker, containers would be cheaper.
Athena is the other point of comparison. Its price depends only on the bytes it
scans, so it favors queries that do much work per byte, such as Q17 and Q18. If
each query at 1\,TB had run on the cheaper of \sys{} and Athena, the workload
would have cost \SFkBestUsd{}, which is 40\% of Athena's price. The
properties of \Sref{sec:properties} let a coordinator move the remaining stages
of a long query to containers at a stage boundary, since a stage reads its
input from S3 and does not care which kind of machine wrote it. We have built
this switch. Its testing is still in progress, and we will report it in future
work.

\subsection{Limitations}
\label{sec:eval-limits}

All runs are single-user, and all prices are the us-east-1 list prices. The
handoff was tested once, at 1\,TB. \sys{} runs its functions only on AWS
Lambda. Its mechanisms assume a multipart upload with numbered parts, a
conditional write, and functions with a fixed memory size and a time limit,
and we have not tested them on another platform.

\section{Related Work}
\label{sec:related}

\paragraph{SQL on serverless functions.} PyWren ran distributed jobs on
stateless functions~\cite{jonas2017occupy}, and later reports described the
limits of such platforms~\cite{hellerstein2019serverless,jonas2019cloud}.
Starling runs SQL queries on AWS Lambda and keeps base tables and intermediate
data in S3~\cite{perron2020starling}. Lambada runs scans and exchanges on
Lambda~\cite{muller2020lambada}. Boxer adds direct network connections between
functions~\cite{wawrzoniak2021boxer}. Skyrise is a query processor built only
on serverless services~\cite{bodner2025skyrise}; its public code runs
hand-written physical plans for the TPC-H queries. A study by the same group
measures serverless compute, network, and storage~\cite{bodner2025empirical}.
Unmodified Spark runs on Lambda as well~\cite{wawrzoniak2024offtheshelf}.
Athena is a commercial serverless SQL service over
S3~\cite{bruno2022computation}. In a 2019 study at scale factor 1,000, it could
not run the full TPC-H workload~\cite{tan2019choosing}.

The three engines closest to \sys{} are Starling, Lambada, and Skyrise. The
coordinator of Starling runs on a virtual machine. Each producer writes its
output as one object whose header locates each partition, so a consumer reads
a partition with two requests, and the user sets the number of tasks per stage
so that the workers do not run out of memory. The driver of Lambada runs on
the user's machine. Its basic exchange writes one file for each pair of sender
and receiver, and its two-level exchange reduces the number of requests at the
price of writing the data twice. A Lambada worker runs the engine in a child
process with a memory limit below that of the function, so that an
out-of-memory error is reported to the driver. Skyrise runs its coordinator
and its workers as functions, and each worker writes one output object. Its
coordinator restarts failed workers, reassigns fragments to more workers, or
aborts the query. None of the three reports a query that outlives its
coordinator, and none retries a task with more memory. \sys{} adds both. Its
shuffle layout gives the two reads per partition of Starling when the producer
writes its output in many chunks through one multipart upload, and it bounds
the PUT requests by the size of the output.

\paragraph{Distributed SQL engines on clusters.} The exchange, at which
\sys{} cuts a plan into stages, goes back to the exchange operator of
Volcano~\cite{graefe1990volcano}, and the partitioning of rows by key across
parallel tasks goes back to shared-nothing parallel database
systems~\cite{dewitt1992parallel}. A task of \sys{} resembles a morsel in
morsel-driven parallelism~\cite{leis2014morsel}, since it processes one part
of a stage's input. Unlike a morsel, a task runs in its own process in a
sandbox, writes its output to S3, and can be retried alone. Trino and Spark
SQL split a
query into stages and exchange data over the network of a provisioned
cluster~\cite{fuller2022trino,sethi2019presto,armbrust2015sparksql}. Spark's
adaptive query execution re-plans a running query from the sizes of its
completed stages~\cite{xue2024adaptive}. \sys{} uses the same information when
it packs consumer tasks and chooses broadcast joins (\Sref{sec:adaptive}).

\paragraph{Data exchange through storage.} Locus combines slow and fast storage
for shuffles on functions~\cite{pu2019shuffling}. Pocket and Jiffy are
elastic stores for the intermediate data of serverless
jobs~\cite{klimovic2018understanding,klimovic2018pocket,khandelwal2022jiffy}.
SONIC chooses, for each edge of a function graph, how to pass the
data~\cite{mahgoub2021sonic}. Primula and Seer shuffle through object
storage~\cite{sanchezartigas2020primula,artigas2022seer}, and the data exchange
of Skyrise handles skew~\cite{justen2022cost}. Riffle, Magnet, and Exoshuffle
merge or restructure shuffle blocks on
clusters~\cite{zhang2018riffle,shen2020magnet,luan2023exoshuffle}. The banded
layout of \sys{} also aims at few and large reads. It reaches this goal inside
one multipart upload per producer, so no merge job runs after the producer
finishes.

\paragraph{Memory sizing.} Sizeless, COSE, and Parrotfish choose the memory
size of a function from monitoring data, Bayesian optimization, or
regression~\cite{eismann2021sizeless,akhtar2020cose,moghimi2023parrotfish}.
ORION sizes and bundles the functions of a serverless
graph~\cite{mahgoub2022orion}, and AutoExecutor predicts the resources of a
Spark SQL query~\cite{sen2023predictive}. These systems size a function before
it runs. \sys{} sizes a task before it runs as well, and it adds a second step:
a task that outgrows its memory becomes a classified failure with a measured
peak, and the retry is sized from that peak.

\paragraph{Functions and provisioned machines.} Cackle runs steady demand on
provisioned machines and bursts on functions~\cite{perron2023cackle}.
Pixels-Turbo uses functions for load spikes~\cite{bian2023cloudfunctions}.
SplitServe runs Spark tasks on functions while new machines
start~\cite{jain2020splitserve}, and Smartpick predicts the mix of functions
and machines for a Spark query~\cite{mohapatra2023smartpick}. Leis and
Kuschewski model the cost-optimal choice of cloud
instances~\cite{leis2021towards}. These systems decide once per query or per
workload. Mid-query re-optimization and query suspension change the plan or
the resources of a query while it
runs~\cite{kabra1998midquery,chandramouli2007suspend}. The switch of
\Sref{sec:eval-discussion} belongs to this second group: it moves a running
query to containers at a stage boundary.

\paragraph{Durable execution.} Beldi, Boki, Durable Functions, and Netherite
make serverless workflows durable through logs and
replay~\cite{zhang2020beldi,jia2021boki,burckhardt2021durable,burckhardt2022netherite}.
\sys{} uses the same idea for its coordinator. Its event log lives in S3, a
successor rebuilds the coordinator's state by replaying it, and the claim of
the next log slot fences the previous coordinator.

\section{Conclusion}
\label{sec:conclusion}

\sys{} is a distributed SQL engine whose coordinator and workers are serverless
functions. All query state that must outlive a sandbox is kept in S3. Three
mechanisms make this design work for large queries. A banded shuffle layout
bounds the number of S3 requests of an exchange. Per-task processes, a memory
gate, and a supervisor confine a memory failure to one task, which then runs
again on a larger sandbox. An event log with a fence lets a successor
coordinator take over a running query. On TPC-H, \sys{} completed all 22
queries at 100\,GB, 1\,TB, and 10\,TB. At 1\,TB it cost 44\% of
Athena's price, and at 10\,TB it cost 45\% of Athena's price in
13\% of Athena's time. Athena answered most short queries faster,
and \sys{} answered most long queries faster. \sys{} is deployed at Eon, where
it runs SQL over database backups and over a managed data lake. Choosing an engine for each
query, and moving the long stages of a query to cheaper machines while it runs,
are the next steps.

\section*{Acknowledgment}
The authors wrote this paper and take full responsibility for its content.
They used Claude (Anthropic) in the Cursor editor as a writing assistant to
help edit the text.


\end{document}